\documentclass[%
 reprint,floatfix,
superscriptaddress,
 amsmath,amssymb,
 aps,
]{revtex4-2}

\usepackage{threeparttable}

\usepackage{enumitem}
\usepackage{graphicx}%
\usepackage{booktabs}

\usepackage{ragged2e}
\setlist[itemize,1]{label=$\bullet$}
\usepackage{tabularray}

\begin{document}

\preprint{APS/123-QED}

\title{What Gets Taught? An Exploration of Astronomy Content and Curriculum Development in Rural High Schools}

\author{Spencer Wilken}
\email{sbh2@illinois.edu}
\affiliation{Department of Astronomy, University of Illinois, 1002 West Green St, Urbana, IL 61801, USA}%

\author{Hamideh Talafian}%
\affiliation{Department of Physics, University of Illinois Urbana-Champaign}%

\author{Leslie W. Looney}
\affiliation{Department of Astronomy, University of Illinois, 1002 West Green St, Urbana, IL 61801, USA}%

\author{Varun Satish}
\affiliation{Department of Astronomy, University of Illinois, 1002 West Green St, Urbana, IL 61801, USA}%

\date{\today}

\begin{abstract}
K–12 astronomy education in the United States has long been characterized by fragmentation: limited instructional time, inconsistent curricular guidance, and outdated or inaccurate depictions of classroom practice. These challenges are heightened in rural schools, where broader educational inequities, including reduced access to advanced coursework, specialized teachers, and instructional resources, further shape what science content students encounter. Although rural communities often possess unique assets, such as dark-sky environments that naturally support astronomy learning, little is known about what astronomy topics rural high school teachers teach or how they design their curricula. Contributing to the research gap and general uncertainty of classroom practices is the absence of both modern astronomy expectations within the Next Generation Science Standards (NGSS) and a national standard course, such as Advanced Placement Astronomy. These factors leave teachers with considerable flexibility when selecting, adapting, or creating materials. In this study, we mapped the status of astronomy content and curriculum development in 59 Illinois high schools and among 62 science teachers. Findings in this study are representative of the state population and show limited to no astronomy curricula exposure in the majority of rural high school systems. Additionally, teachers prefer to source materials from various, self-decided sources, which often offer little alignment with NGSS standards.
\end{abstract}

\maketitle

\section{\label{sec:intro}Introduction}
Despite astronomy’s long-standing presence in American secondary science education, the current understanding of how astronomy is taught in high schools remains vague. This uncertainty is due, in part, to both outdated literature and the difficulties of isolating ``astronomy" as a separate endeavor from the other core physical sciences of chemistry and physics \cite{Crull1949}. In fact, astronomy’s presence can neither be accurately assessed nor monitored through an \textit{assumed} science classroom sequence, as there are no nationwide science standards clearly dictating astronomy's inclusion as either a stand-alone course or as units within another course. And, unlike chemistry and physics, astronomy does not benefit from even \textit{partial} standardization or instructional separation through an Advanced Placement curriculum. In other words, astronomy's integrated status makes finding and measuring its presence quite challenging.

Given this, the closest approximation to such a national science framework for astronomy topics are the Next Generation Science Standards (NGSS). Twenty states, including Illinois (the data source state for this study), have formally adopted the NGSS life and physical science guidelines for their public school districts. An additional 29 states have adopted these standards in part \cite{NGSS2013}. Within the NGSS, the five standards most strongly aligned with astronomy appear under the broader category of ``ESS: Earth and Space Science," with no restrictions on \textit{where} in a school's course sequence they should appear. Therefore, teachers frequently distribute astronomy standards, such as \textit{HS-ESS1: Earth's Place in the Universe}, across Earth science, physics, chemistry or elective science courses \textit{if they appear at all}. Even when these standards are present, they are often broadly defined, and teachers may struggle to translate them into coherent instructional practices. Because of this inherent variability, our goal is to identify astronomy wherever and however it appears, rather than assuming it is confined to a particular science course. We use the NGSS guidelines, combined with the content that appears in introductory astronomy course texts, as a practical foundation for defining and identifying the basic astronomy topics most likely to be present. 

A clear and updated understanding of astronomy content coverage in high schools is essential for informing the design of professional development activities and curriculum interventions. Without empirical insights into what content is taught, how it is being taught, and the constraints teachers are experiencing, reform efforts risk misalignment with teachers’ needs and concerns \cite{Talafian2025, Desimone2015}. And, since the COVID-19 pandemic, classroom practices have undergone substantial changes, yet these shifts remain unaccounted for \cite{Jacob2024}. Teacher challenges may be amplified in rural high schools, which already face structural constraints such as limited access to instructional resources and professional development opportunities. As such, we focus our cataloging efforts in these communities. 
\newline

This study addresses the following research questions:

\begin{enumerate}
\item \textbf{Representativeness.} Is our sample of schools representative of the broader population of rural schools in Illinois?

\item \textbf{Opportunity to Learn.} What opportunities to learn astronomy exist in rural high school science classrooms, as measured by content exposure and depth?

\begin{enumerate}
\item \textbf{Standards Alignment.} How well do observed astronomy topics align with state standards?
\item \textbf{Curricular Placement.} Where does astronomy content appear within the broader secondary science curriculum?
\end{enumerate}

\item \textbf{Curriculum sourcing.} What instructional resources and sourcing strategies do rural teachers utilize to enact astronomy learning opportunities, and how do these resources shape Opportunity to Learn (OTL) in rural contexts?
\end{enumerate}

Our results have implications for both research and practice in science education. By providing an up-to-date picture of astronomy instruction in rural high schools, the findings can inform the design of professional development and curricular resources that are responsive to teachers’ needs and concerns. More broadly, the study offers evidence that can guide state and national stakeholders in clarifying standards and implementation guidance for astronomy within secondary science education frameworks. 

\section{Literature Review}
Limited prior research has characterized the status of astronomy education in science classrooms both internationally and within the United States. However, far less attention has been given to how astronomy is enacted in modern rural U.S. high schools, until now. 

\subsection{\label{sec:PreviousWork}Previous Efforts to Document Astronomy Instruction in the US High Schools}

One of the earliest large-scale efforts to specifically characterize modern high school astronomy education was conducted in the mid-1980s by Sadler and Luzader, who sought to catalog the structure, instructor background, and prevalence of stand-alone astronomy courses in Boston-area high schools. Their work aimed to inform the design of a novel astronomy curriculum emphasizing ``modern'' computing skills. This study estimated that approximately 9\% of U.S. high schools offered a regular astronomy course, and that 56\% of schools had teachers covering structured astronomy units within physics or Earth science courses \cite{Sadler1990}. Two decades later, national survey work by \citet{Krumenaker2009} reached a similar conclusion, estimating that 11--13\% of high schools offered a stand-alone astronomy course. 

In this regard, subsequent regional survey work by \citet{Plummer2010} expanded analysis by examining the broader instructional contexts (i.e. other science classes) in which astronomy content could appear. Consistent with earlier studies, their work found that astronomy content was more often distributed as units across multiple science courses rather than confined to a single elective course, which appeared in 11\% of their sampled schools. Additionally, they uncovered that the average classroom's astronomy topic coverage was limited to a few days of instruction per state standard per semester \cite{Plummer2010}.

More recent work on the subject further analyzed how often astronomy appears as a contextual framework (or ‘wrapper’) for teaching broader physical science concepts rather than as a stand-alone disciplinary subject \cite{vieyra2020integration}. In these cases, astronomical phenomena, such as planetary motion and spectroscopic redshift, are leveraged to introduce or reinforce the physics disciplinary core ideas of gravity and light. 

\subsection{The Importance of Astronomy Instruction in Rural High Schools}

Education research has repeatedly shown that rural students' experiences in science classrooms and their attitudes toward STEM differ from those of their urban counterparts. Rural students, on average, encounter fewer advanced science course opportunities \cite{Saw2021}, enter math courses later and exhaust math progression options sooner \cite{Anderson2011}, and are less likely to report ``enjoying'' science classes \cite{lyons2014relevant}. Nationwide course enrollment statistics (last collected in 2009) further reflect this disparity: a higher percentage of high school graduates from urban (32\%) and suburban (39\%) schools complete biology, chemistry, and physics courses compared with 20\% of students from rural schools \cite{NCES_Report2014}. There is also a modest gap---about 4\%---between urban and rural or small-town students' enrollment in STEM degree programs within three years of graduating from high school \cite{Saw2021}.

Similarly to their students, rural teachers also experience science career pathways, institutional pressures, and resource availabilities that differ substantially from those of urban teachers. Rural teachers are less likely to teach from professionally compiled AP or IB curricula, less likely to have access to professional development opportunities, and are more likely to cover a wider range of science subjects within their schools \cite{Saw2021,baird1994comparison}. In the most remote schools, teachers may be responsible for both middle and high school science courses, potentially teaching the same group of students for up to seven consecutive years (as observed in one of the schools included in our study's sample). This classroom continuity can lead to highly specialized curricular scenarios that would be unlikely to occur in larger suburban school settings.

Indeed, interviews with science teachers reveal that many perceive themselves as operating within more flexible instructional contexts than their urban counterparts \cite{Goodpaster2023}. While adapting curricula from existing sources is not unique to rural teachers \cite{tran2023teacher}, rural educators may face a greater challenge in modifying existing science content to align with the skills and interests of their students, as rural students are more likely to view science curricula as less relevant to their lives compared with their urban peers \cite{lyons2014relevant}.

Ultimately, this interplay between rural teacher agency and rural student experiences directly shapes the nature of science curricula developed and delivered in rural high schools, and astronomy is no exception. Accounting for these locale-dependent expectations and student skill-sets suggests that astronomy education in rural settings may differ substantially from its previously-researched urban and suburban counterparts---beyond just the often-assumed rural dark-sky availability. As such, rural astronomy education warrants an independent study to better understand how teachers collect and determine their content to meet student needs. 

It is reasonable to predict that rural astronomy course offerings may be particularly constrained by the well-documented challenges rural schools face in staffing science teacher positions \cite{goldhaber2020teacher}. These constraints are compounded by logistical factors such as smaller school facilities and smaller student enrollments \cite{mccracken1991differences}, and a greater distance from science institutions and professional astronomy opportunities. The exact impacts of such a situation on astronomy’s status within a school remains to be measured. 

\subsection{Opportunities to Learn Astronomy at the High School Level}

Opportunities to learn astronomy at the high school level matter both for content acquisition and for students' broader engagement with science. Although the precise outcomes of such opportunities remain the subject of active research, previous large-scale studies suggest that introducing astronomy units---particularly inquiry-based laboratory activities---into other science courses can produce moderate increases in students' interest in science, though not to the degree associated with sustained, long-term instruction \cite{Fitzgerald2016InquiryAstronomy}. 

At the collegiate level, astronomy courses have also been associated with fostering more positive attitudes toward science \cite{Flohic2017Comparing}, and there is evidence of a potential relationship between early engagement with astronomy and later retention in STEM-related careers \cite{Bergstrom2016}. From an equity perspective, providing access to astronomy coursework aligns with the broader principle that all students should have opportunities to study a rich and diverse array of subjects, including advanced disciplinary content \cite{LaCour2017}. Together, these arguments underscore that access to astronomy is not peripheral but central to expanding students' scientific horizons and future pathways.

In this study, we conceptualize access to astronomy through the Opportunity to Learn (OTL) framework. Historically, OTL has been used to evaluate the quality and distribution of curriculum and instruction across schools \cite{BrewerStacz1996,BursteinWinters1994, Marzano2000,McDonnell1995,Porter1995,BlankPorterSmithson2001,Stevens1996}. The core assumption underlying OTL is that students' academic outcomes are closely related to the learning opportunities made available to them \cite{Porter1995,BlankPorterSmithson2001}. Other conceptualizations frame OTL as a dynamic, situative construct shaped by both educational setting affordances and learner characteristics \cite{Gee2008,GreenoGresalfi2008}. In this sense, OTL encompasses not only what content is offered, but also the extent to which students are positioned to participate in valued disciplinary practices within a given learning community \cite{KangTalafianTschida2023, Perry2024}.

At the classroom level, OTL has been operationalized as a multidimensional construct that includes content coverage, content exposure, content emphasis, and the quality of instructional delivery \cite{Wang1998}. Empirical studies have linked stronger OTL measures to improved student learning outcomes \cite{AbediHerman2010,Boscardin2005}. Content exposure refers to the amount of instructional time devoted to specific disciplinary topics as well as the depth of engagement with those topics \cite{McDonnell1990,Winfield1987}. Quality of instructional delivery, while less consistently defined, often includes elements such as instructional pacing and the nature of student--teacher interactions \cite{StevensonStigler1994}. 

In this study, we operationalize OTL primarily through students’ exposure to astronomy content rather than through evaluations of instructional quality or learning experiences. Here, content exposure is treated as a binary metric—indicating simply whether astronomy content is present or absent in the curriculum. While we conducted alignment analyses with the Next Generation Science Standards (NGSS), the lack of granular time-allocation data precludes claims regarding instructional depth or quality. Consequently, our analysis focuses on documenting whether, and to what extent, high school students are provided access to astronomy content.

Both updated answers and further contextualizations of these research areas will provide a necessary perspective to the national trends within high school astronomy education. These trends can, in turn, inform astronomers on how to best partner with teachers to create usable curricula that builds upon the existing resources specific to rural schools.

\section{Methods}
This paper is part of a larger study gauging the current landscape of teaching astronomy in Illinois. In this work, we focus on what content is covered in rural high schools and how teachers source their curriculum materials. This study used a conversion mixed design\cite{teddlie2011mixed} in which semi-structured interview data were analyzed thematically and then quantitized \cite{sandelowski2009quantitizing} into a case-by-theme matrix to examine the prevalence of themes.

\subsection{Participant Demographics}

We contacted 171 Illinois high schools, classified as Rural--Distant (42) or Rural--Remote (43) according to the National Center for Education Statistics (NCES) locale codes \cite{NCESLocale} (henceforth, ``rural'' for our work), and sent out 128 invitational, ``opt-in to an interview'' emails to the schools who provided teacher information. We employed purposive sampling to identify rural science teachers most likely to cover space-related content. Front office staff at each school were asked to recommend ``the teacher \textbf{most likely} to cover space-related content'', and those teachers were invited to participate in an interview. 

The final participant sample consisted of 62 rural science teachers representing 59 Illinois high schools. (The slight disparity is due to the fact that at three schools, two science teachers were jointly identified and interviewed.) The participating schools exhibited various structures; some operated as combined junior--senior (7--12th grade) campuses, and in seventeen cases a single individual served as the sole science teacher for the entire school. In three schools, administrators reported that no active science teacher or science courses were currently in place, allowing us to document the complete absence of science instruction in those contexts as well.

\begin{figure}[!tbp]
 \centering
 \includegraphics[width=1\linewidth]{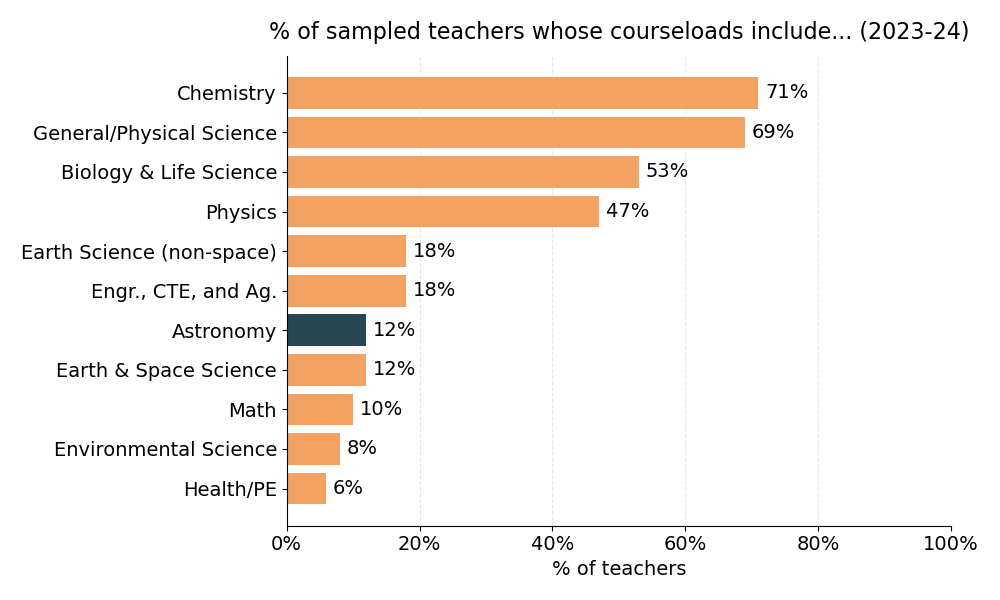}
 \caption{Percentage of sampled teachers whose 2023–2024 course assignments included each subject area, as reported to the state. Chemistry (71\%) and General \& Physical Science (69\%) were most common, while astronomy-related coursework appeared in 6 (12\%) of teachers’ assignments (one teacher added an Astronomy course after our interview data was collected.) (N = 51 reporting)}
 \label{fig:courseloads}
\end{figure}

Biology and Life Science was the most common area of science preparation among sampled teachers (see Table \ref{tab:Demographics}). A majority of teachers held multiple endorsements across both science and non-science domains, and because endorsements are not mutually exclusive, total counts exceed the number of sampled teachers. Teachers also reported their complete course loads, with Chemistry being most common, as shown in Figure \ref{fig:courseloads}.

\begin{table}[!htbp]
\caption{Teacher Participants’ Educational Background and Astronomy Preparation (N = 95 Certifications Across 62 Teachers)}
\label{tab:Demographics}
\scriptsize
\setlength{\tabcolsep}{2pt}
\renewcommand{\arraystretch}{1.1}

\begin{tabular}{@{}p{0.30\columnwidth} p{0.40\columnwidth} c c@{}}
\toprule
\textbf{Preparation \newline Indicator} & \textbf{Categories} & \textbf{n} & \textbf{\% of teachers} \\
\midrule

Primary Degree Field & Biological Sciences & 26 & 50\% \\
      & Physics Sciences & 15 & 29\% \\
      & Other & 11 & 21\% \\
      & Unknown & 10 & -- \\

\addlinespace[0.6em]

Certifications* & Astronomy Certification & 1 & 2\% \\
    & Earth \& Space Sci. Cert. & 2 & 3\% \\
    & Life Sciences & 19 & 31\% \\
    & General Sci & 15 & 24\% \\
    & Chemistry & 11 & 18\% \\
    & Physics & 9 & 15\% \\
    & Other & 38 & -- \\

\addlinespace[0.6em]

Highest Degree & Bachelors & 35 & 56\% \\
    & Masters** & 21 & 34\% \\
    & Unknown & 6 & 10\% \\

\bottomrule
\end{tabular}

\vspace{2pt}
\raggedright
\scriptsize *Teachers can hold multiple \\
\scriptsize **Two with doctorates in progress as shared via interview.
\end{table}

\subsection{Data Sources}
The bulk of the data was collected through semi-structured interviews conducted in the spring and fall of 2023. Interview conversations ranged from 8 to more than 50 minutes and were recorded and transcribed for analysis. Our interview protocol included questions about the teacher’s educational background (degree, endorsements, and training), course load, curriculum sources, and whether they incorporated astronomy-related content into any of their courses. If the teacher covered astronomy, we explored which subjects included astronomy content, instructional methods used, and motivations for its inclusion If no astronomy-related content was covered, we discussed potential challenges or reasons for avoiding space-related discussions. Although the complete interview protocol consisted of 8 open-ended questions, the present analysis centers around these few inscribed in the box below:

\begin{figure}[h]

\setlength{\fboxsep}{6pt} 

\fbox{%
\begin{minipage}{\dimexpr\columnwidth-2\fboxsep-2\fboxrule\relax}

\centering
\textbf{Interview Protocol}

\vspace{0.2em}

\textit{Send invitation emails to science teacher candidates (as identified by front desk staff—primarily physical science teachers, but not always), and arrange a time for a call.}

\vspace{0.4em}

\begin{itemize}
\setlength{\itemsep}{2pt}
\setlength{\parskip}{0pt}
\setlength{\topsep}{2pt}

\item \textit{Preliminary, required script to optionally opt in.}

\item Which astronomy topics, if any, do you cover in your classes? To what extent?

\item[] \textit{If applicable:}

\item What do your astronomy lessons usually look like?

\item Did you create your own curriculum? Where do you source it?

\item Are external astronomy resources (e.g., \textit{field trips, guest speakers, planetarium visits}) included in your teaching?

\end{itemize}
\end{minipage}%
}
\end{figure}

All interview recordings were transcribed via Adobe Premiere Pro, manually corrected, and then imported into MAXQDA \cite{verbi2024maxqda} for organization, de-identification and coding. 

Two teachers additionally shared their complete instructional materials, including lesson plans, slides, in-class assignments, and project descriptions. Gaps in endorsement and course-load information were subsequently collected using Illinois School Board of Education (ISBE) 2023--2024 public records acquired through Freedom of Information Act requests and Illinois Report Card (IRC) \cite{IllinoisReportCard} data when necessary. Full data collection details are provided in Table \ref{tab:data_sources}.

\begin{table}[!htbp]
\caption{Summary of data sources used in this study.}
\label{tab:data_sources}
\centering
\small
\renewcommand{\arraystretch}{1.8}

\begin{threeparttable}

\begin{tabular}{p{0.22\linewidth} p{0.70\linewidth}}
\hline
\textbf{Data Type} & \textbf{Number of Data Collected} \\
\hline

Interview \newline Response &
52 interviews, 8--50+ minutes in length \newline \indent 53 total teachers\tnote{a} \\

Email \newline Response &
9 emails\tnote{b} \\

Curriculum Material &
101 items (Exams, slides, and worksheets used)\newline
3 teacher-prompted AI outputs from in-class activities created with Google GeminiAI (2023) \\

Illinois' Public Records &
Teacher certifications, teacher courseloads\tnote{c}, and school demographics \\

\hline
\end{tabular}

\begin{tablenotes}[flushleft]
\item[a] One interview featured two teachers simultaneously who were transitioning between an older astronomy and a new Earth Science course that semester. Both teachers provided insights into previous astronomy curriculum and new course goals.
\item[b] Six responses addressed the full list of survey questions. Three were anticipatory responses to the initial meeting request and did not review all interview questions while still providing helpful data.
\item[c] Public records were used to fill gaps from provided interview data. 
\end{tablenotes}

\end{threeparttable}
\end{table}

\subsection{Data Analysis Methods}

Given the variety investigated areas and sources for data, each research question and subpart required a nuanced and tailored analysis approach. 
Overviews of interview segmentation decisions for research questions 2a, 2b, and 3 are provided in Table~\ref{tab:data_collection_methods}. 

\begin{table*}[t]
\caption{Data Segmentation Methods for Research Questions 2 and 3}
\label{tab:data_collection_methods}
\footnotesize
\setlength{\tabcolsep}{4pt}
\renewcommand{\arraystretch}{1.15}
\begin{tabular}{@{}p{0.20\textwidth} p{0.36\textwidth} p{0.40\textwidth}@{}}
\toprule
\textbf{Thematic Topic Area} & \textbf{Codes} & \textbf{Comments} \\
\midrule

Astronomy Content/Topics &
\textbf{Highlight quotes containing:}
\begin{itemize}[leftmargin=1.2em, itemsep=0pt, topsep=2pt, parsep=0pt, partopsep=0pt]
 \item Astronomy-related subjects or ideas
 \item Red herring notes for Earth science/aerospace
\end{itemize}
&
Use list of all topics to create 13 larger categories; duration and conversational catalyst were not considered.
\\[0.4em]

Depth of Astronomy Content Exposure &
\textbf{Review full interview for presence of:}
\begin{itemize}[leftmargin=1.2em, itemsep=0pt, topsep=2pt, parsep=0pt, partopsep=0pt]
 \item NGSS standard \& basic topics
 \item Advanced astronomy subjects
 \item Labs \& projects
 \item Trips \& night observing
\end{itemize}
&
Additional codes were used to note:
\begin{itemize}[leftmargin=1.4em, itemsep=0pt, topsep=2pt, parsep=0pt, partopsep=0pt]
 \item Presence of a ``stand-alone course''
 \item Considerable pre-9th grade astronomy
 \item \textbf{Red herrings:} not directly astronomy (Earth science or aerospace/rocket mechanics), not in grades 9--12, not within 4 years, teacher's prior school, not regular, unclear
\end{itemize}
\\[0.4em]

Curriculum \& Education Resources &
Resource mentions: specific and nonspecific.

Specially noted resources:
\begin{itemize}[leftmargin=1.2em, itemsep=0pt, topsep=2pt, parsep=0pt, partopsep=0pt]
 \item Trip/night observing
 \item Telescopes
 \item AI
 \item Planetariums (mobile \& immobile)
\end{itemize}
&
Additionally noted contextual excerpts of teacher descriptions of how they use or modify each resource to account for self-teaching vs.\ teaching students.
\\

\bottomrule
\end{tabular}
\end{table*}

\subsubsection{Segmentation of Interview Data for RQ2:\\Content Exposure and Depth}
Research question 2 and its subparts required careful segmentation to identify OTL content exposure and depth. Segments in this study were defined as meaningful turns of talk occurring during each round of interviews, regardless of length. Based on this definition, we collected 258 excerpts from 51 teachers' responses describing their astronomy instructional topics. The remaining 8 sampled teachers reported no astronomy content within their science courses, and confirmed it was unlikely another teacher had astronomy content within their courses. 

These topic-discussion excerpts, which ranged from single words to multi-sentence phrases, included content from both (1) structured curricula and (2) spontaneous student inquiries that teachers addressed in their classes. No consideration was given to the topic's frequency, prior planning, or rigor of classroom review. For example, during the first pass of topic coding, we highlighted the full teacher quotations:
\begin{quote}
\textit{``I get a lot of questions about, like, the planets and, like, black holes and other galaxies.''}

\textit{``the main thing I talked about was, like, the life cycle of stars and the origin of the solar system.''}
\end{quote}

After coding 25\% of the excerpts (65 quotes) for RQ2, we reached a saturation point where codes became repetitive. Using these 65 randomly sampled quote excerpts as a guide, the primary coder developed an 11-category ``Astronomy Topic'' rubric. Both coders then collaboratively reviewed the same 65 guiding excerpts and introduced two additional categories (\textbf{Light} and \textbf{Non-specific Applied Astronomy}) for the final 13-category rubric. Table \ref{tab:Topics_defined} in the Appendix summarizes each topic category and operational definitions.

All 258 extended interview excerpts were then exported from MAXQDA into Excel for further segmentation into their component references. From our examples above: ``\textit{I get a lot of questions about, like, the planets and, like, black holes and other galaxies}'' became ``planets,'' ``black holes,'' and ``other galaxies,'' and were then coded as \textbf{Planetary System Properties, Black Holes,} and \textbf{Galaxies and Cosmology}.

Similarly,
\textit{``the main thing I talked about was, like, the life cycle of stars and the origin of the solar system''} became \textit{``life cycle of stars'' and ``origin of the solar system,''} and were then coded as\textbf{ Stellar Physics} and \textbf{Planetary System Properties}.

More interpretive cases required additional coder judgment. For example, in one emailed response a teacher described classroom activities including a ``balloon lab,'' which we interpreted under \textbf{Galaxies \& Cosmology} due to its common instructional use as a model of universal expansion. All remaining segmented quotes were then coded independently according to the established 13-topic rubric. Intercoder reliability was assessed by independently coding 80 randomly selected phrase excerpts, yielding a match rate of 87.5\%. 
\newpage
\subsubsection{Rubric Development for Assessing RQ2:\\Depth of Astronomy Exposure}

Schools were then evaluated holistically using a collaboratively-developed, 0--10 rubric (see Table~\ref{tab:astronomy-rubric}), representing the overall astronomy educational opportunity a high school student could reasonably encounter before graduation if they enrolled in all available physical science courses, as taught by the interviewed teacher(s).

First, the same excerpts coded for topic frequency were used again to inform the top two rows' scores in the exposure depth (Table \ref{tab:astronomy-rubric}) within their contexts. These astronomy topics were classified as either basic or advanced (see breakdown in Table \ref{tab:Topics_defined}) and scored accordingly. Conversely to the first part of RQ2, instructional depth was considered. For example, if a topic was contextualized as a one-off subject introduced by a single student's question, it was generally not scored unless it informed a larger, sustained classroom discussion. We also limited scoring to content offered within four years prior to the interview.

Secondly, coders scored the presence of instructional components such as lengthy astronomy-related projects, laboratory activities, field trips, and night-sky observations. In cases were the teacher's description was not explicit, we had to determine whether an activity qualified as a project or lab. This involved evaluating the teacher’s description of content's depth and duration, as well as how students engaged with it during and outside of class time. However, once an activity was classified as a project or lab, no further point judgment was made. In other words, our rubric does not distinguish between a multi-week exoplanets lab and a two-day literature review project on Apollo missions; instead, it treats each case as a binary: “Is this a project?” followed by “Are there multiple projects or lab activities?”

Because solar-eclipse-observing trips are neither a structured nor repeated component of astronomy curricula (and will not be relevant to Illinois high schools again until 2153), they were excluded from scoring.
\vspace{.2pt}
\begin{table}[!htbp]
\centering
\scriptsize
\caption{Rubric categories used to evaluate astronomy content exposure depth in high school classrooms.}
\label{tab:astronomy-rubric}

\begin{tblr}{
 width=\columnwidth,
 colspec={|Q[c,m,wd=2.5cm]|X[l,m]|},
 hlines,
 row{1}={font=\bfseries},
 rowsep=2pt
}
Category & Description \\

{NGSS + Basics\\(0--5)} &
Score based on a count of basic topics covered, as described in Table \ref{tab:Topics_defined} in the Appendix. Saturation at 5.\\

{Advanced Topics\\(0--2)} &
Coverage of ideas that extend beyond standards, such as exoplanets, inflation, black holes, dark matter, and habitability. \\

{Projects and Labs\\(0--2)} &
Extent, duration, and depth of astronomy-related projects in high school classrooms. Includes labs with problem-solving components, not just non-interactive visualizations. \\

{Trips \&\\Night Observing\\(0--1)} &
Whether the school offers semi-regular astronomy-related trips or organizes structured night observing (off school grounds). \\
\end{tblr}

\end{table}

Our intercoder process was informed by the methods outlined in \citet{campbell2013coding} for qualitatively evaluating long form, semi-structured interviews. Minimum and maximum rubric values were determined by the extreme case interviews within this study and may not transfer to urban and suburban locales. Our final RMS value across school 0-10 coder rubric scores was 1.05.

During our full interview analysis, coders also noted whether the teacher described substantial middle school astronomy or an ``eponymous,'' stand-alone astronomy course. These factors, although strongly related to final scores, did not directly inform the rubric scoring as the presence or title of a course alone does not directly indicate the breadth or depth of astronomy content covered.

\subsubsection{Analysis Methods for RQ3: Resources}

For RQ3 in this paper, transcripts were coded by the primary coder for explicit instructional resource mentions (N = 41 interviews with at least one example resource mentioned). These references to resources were then tallied into specific categories, such as textbooks, web sources, videos (both film and non-film), professional curricula (e.g. Project Lead the Way, Advanced Placement), or shared materials from other teachers. We based our determination of a teacher’s curriculum sourcing method on the specific resources the teacher mentions and how they report using them. We then further classified each teacher's primary curriculum creation strategy into one of two categories: following professional curriculum with minimal adjustments and augmentation, or completely self-sourced. If the teacher shared specific details about their astronomy curriculum, that information was prioritized in category determination. Otherwise, in the absence of astronomy-specific information, we based the classification on their general science curriculum practices.

\section{Findings}

\subsection{RQ1. Sample Representativeness}
For the first research question, we conducted a two-sample Kolmogorov--Smirnov (K--S) test to determine whether the 59 sampled rural schools were representative of the total population of Illinois rural high schools ($N = 168$ schools with complete Illinois Report Card data). We compared the two groups across three publicly-available demographic and academic indicators \footnote{Analogous indicators were used to determine the distinctiveness of rural schools relative to urban, suburban, and town locales [54].} obtained from the Illinois Report Card database: (1) percentage of low-income students, (2) science proficiency rates in 11th grade, and (3) total school enrollment \cite{IllinoisReportCard}. For each indicator, we tested whether the empirical cumulative distribution functions of the sampled schools differed significantly from those of the statewide rural population.

Our analysis revealed no statistically significant differences across all three indicators---low-income percentage, science proficiency rates, and enrollment---between the sample and the full rural population. Statistical values are reported in Table \ref{tab:sample_comparison}. 

\begin{table}[!htbp]
\caption{Comparison of the sample to the statewide rural high school population. Kurtosis and skew scores provided for non-normal distributions.}
\label{tab:sample_comparison}
\centering
\scriptsize
\renewcommand{\arraystretch}{1.25}
\setlength{\tabcolsep}{3pt}

\begin{threeparttable}
\begin{tabular}{p{0.24\linewidth} p{0.27\linewidth} p{0.27\linewidth} p{0.12\linewidth}}
\toprule
\textbf{Measure} & \textbf{Our Sample} & \textbf{Statewide} & \textbf{K--S, $p$} \\
\midrule

Student \newline Enrollment &
Avg: 159\newline
Med: 138\newline
Kurt: 0.600\newline
Skew: 0.917 &
Avg: 170\newline
Med: 155\newline
Kurt: 1.68\newline
Skew: 1.16 &
0.09, 0.852 \\

\midrule

\% Science Proficient
11th Grade Students &
Avg: 51.1\%\newline
Med: 52.2\%\newline
Kurt: $-0.176$\newline
Skew: $-0.53$ &
Avg: 52.9\%\newline
Med: 53.5\%\newline
Kurt: 0.014\newline
Skew: $-0.508$ &
0.09, 0.809 \\

\midrule

\% Low-Income Families &
Avg: 43.8\%\newline
Med: 43\%\newline
Kurt: 0.647\newline
Skew: 0.123 &
Avg: 43.1\%\newline
Med: 42\%\newline
Kurt: 2.47\newline
Skew: 0.791 &
0.09, 0.863 \\
\bottomrule

\end{tabular}
\end{threeparttable}
\vspace{-8pt}
\end{table}

These results indicate that the sampled schools reasonably reflect the broader population of rural Illinois high schools.

\subsection{RQ2. Opportunities to Learn Astronomy in Rural High Schools}
\begin{figure}[h]
 \centering
 \includegraphics[width=1\linewidth]{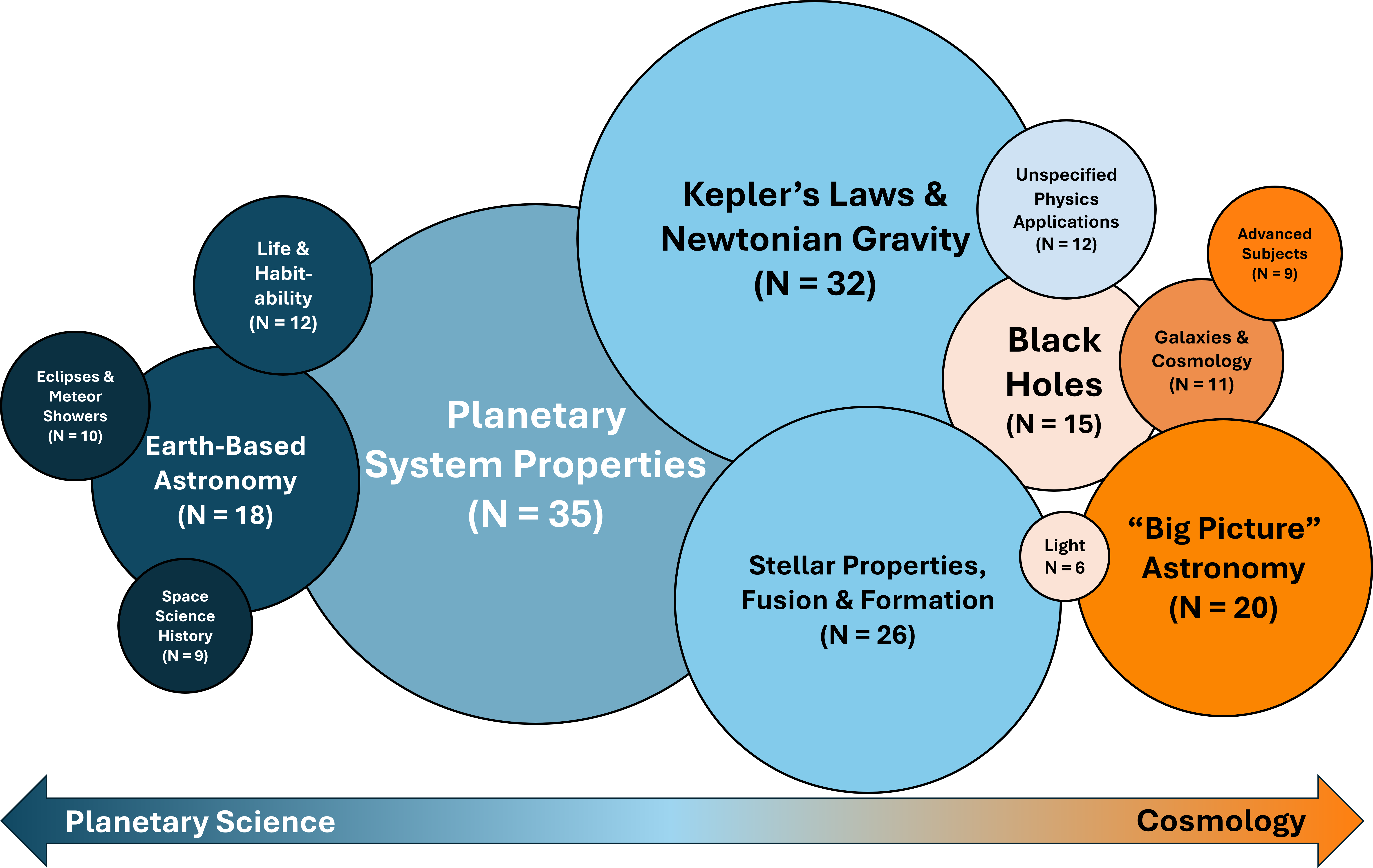}
 \caption{The exposure frequency of each topic appearing, by school with size relative to frequency. Schools which mention of each topic are counted. The single most common astronomy topic was planetary system properties, which appears as part of curricula or conversations in 35 schools. We mapped topics by similarity, from smaller-scale sciences (left) to larger-scale, cosmologically-aligned subjects (right). 
}
 \label{fig:bubble}
\end{figure}

For RQ2 (content exposure OTL), our thematic analysis indicates that solar system and planetary science content represent the most frequent content areas that the students were exposed to in rural science classrooms, followed closely by Keplerian planetary dynamics and Newtonian mechanics. That being said, this finding does not go so far as to suggest there was a standard sequence. Topics traditionally viewed as foundational---such as Kepler's laws, element production via stellar fusion, and solar system ``trivia''---may be skipped in the same classroom that otherwise discusses special relativity and black holes. In other classrooms still, astronomy is presented primarily as a historical timeline of scientific progress or memorable characters and their golden noses, with little to no reference to modern discoveries or their applications. More advanced subjects, such as dark matter and dark energy, were reported by 15\% (9/59) of sampled rural schools. No topic was guaranteed to appear within a school's curriculum, and topic sequencing varied substantially across school districts. The exposure frequency of each topic (by school count) across the thirteen categories defined in Table~\ref{tab:Topics_defined} are summarized in Figure~\ref{fig:bubble}. 

Although topic exposure frequencies provide a descriptive overview of what astronomy content appears in rural classrooms, appearance alone does not capture students' actual opportunities to learn astronomy. The presence of isolated topics, particularly when embedded sporadically across different courses or when brought up in one-off conversation, may overestimate the exposure students receive. To account for the substantial variability in exposure, we applied the rubric in Table~\ref{tab:astronomy-rubric} to evaluate content exposure depth.

\begin{figure}[h]
 \centering
 \includegraphics[width=1\linewidth]{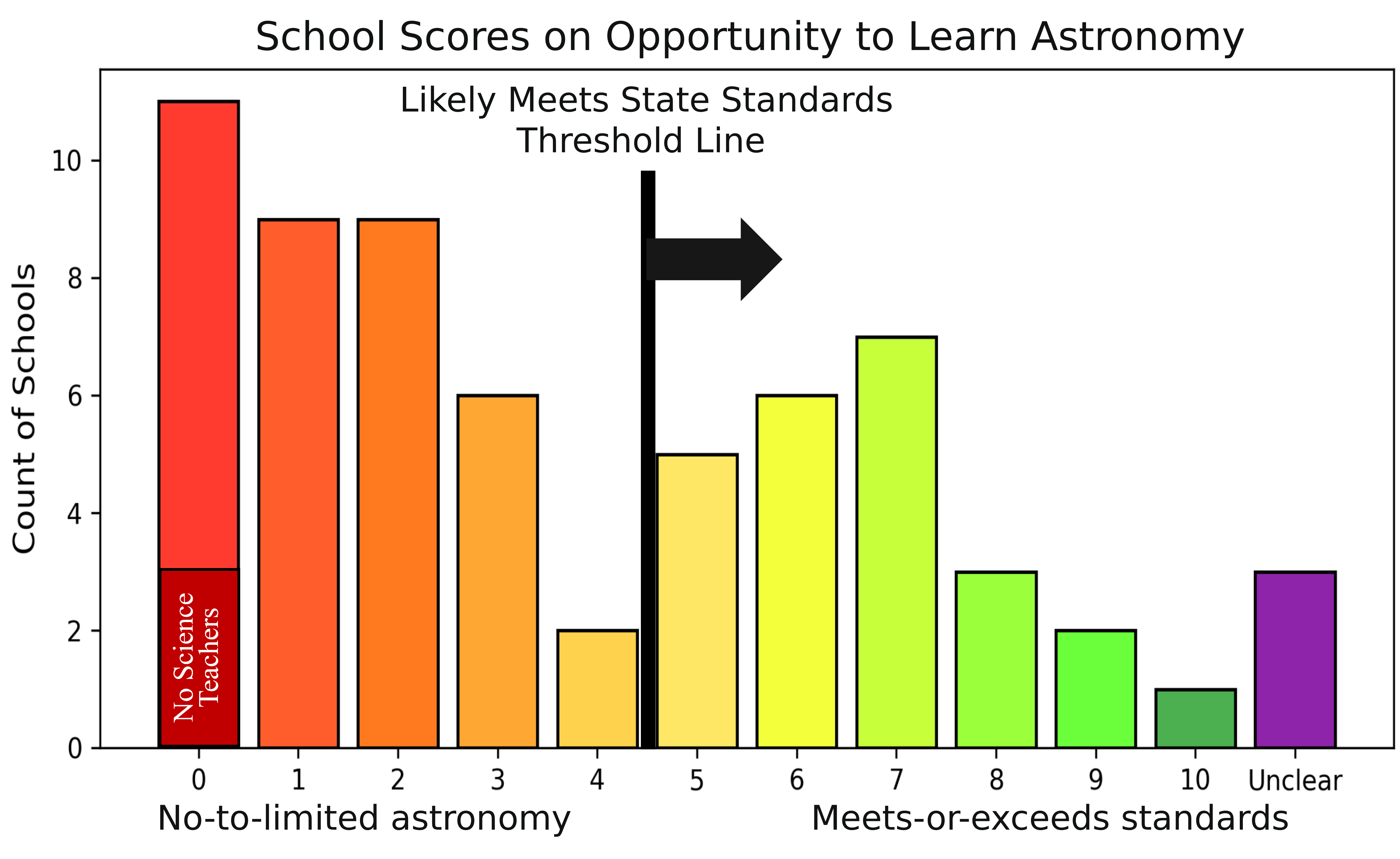}
 \caption{Distribution of school scores on the Opportunity to Learn content exposure and depth rubric (0–10), representing the amount of astronomy content a student could be exposed to over grades 9–12 within a four-year window. Schools scoring higher than a 4 had sufficient topic mentions that aligned with NGSS standards. (N~=~62 schools)}
 \label{fig:extent_histogram}
\end{figure}

Additionally, we scored teacher incorporation of hands-on laboratory activities, observing sessions, and dedicated astronomy trips, as well as teachers' own descriptions of the effort and time devoted to each topic's lesson. This approach provides a more holistic estimate of astronomy's status within the school curriculum. We present our total scores by school in Figure \ref{fig:extent_histogram}. The figure illustrates the varying levels of astronomy exposure and depth across rural high schools. Schools on the left side of the graph, represented by red and orange shades, have had little to no exposure to astronomy content with shallow depth. Moving toward the right side of the graph, the yellow and green shades indicate progressively greater exposure to astronomy with more variety and depth. For example, a school ranked 8 has likely covered all the basic astronomy content categories listed in \ref{tab:astronomy-rubric}, introduced some advanced topics, incorporated astronomy-related labs or projects, and organized at least one astronomy-themed field trip.

\vspace{-5pt}
\subsubsection{Select Cases of No-to-Limited Astronomy}

As shown in Figure~\ref{fig:extent_histogram}, high school astronomy coverage tends to be limited or non-existent. These schools offer minimal astronomy learning opportunity for their students. Some teachers offered insight into why this scenario occurred: in nine schools scoring below a 3 on the rubric, the absence of astronomy content was attributed to either a highly robust \textit{or} a highly uncertain curriculum prior to ninth grade.

For example, one joint junior/senior high school teacher, whose degree is in crop sciences, described adapting a ``space-camp''-style competition inspired by the 2017 Netflix documentary \textit{The Mars Generation} and supplemented with free online curricula for her 8th grade science class. She designed five collaborative engineering challenges modeled on real NASA-inspired scenarios explored in the documentary, including simulating a shuttle landing with an egg passenger, constructing a heat shield to protect a chocolate bar, and designing a Mars rover obstacle course. The same teacher emphasized that these activities sparked student interest by leveraging students' familiarity with contemporary ``hot topics'' such as space travel, while also cultivating transferable skills including engineering thinking and teamwork. She expressed a strong commitment to making science relevant, noting that although many of her students would not pursue astronomy careers, they remained eager to engage with the science in ways that felt applicable to their futures. However, she confirmed that due to this robust coverage in 8th grade, her 9-12th grade physical science courses contained no astronomy content. 

In another case, a physical science teacher described a volatile middle school curriculum that created too much uncertainty to allow for astronomy handoff.

\begin{quote}
\textbf{Teacher:} ``No, I don't currently teach any chapters that are specific about space. I used to years ago when we would prepare students for the Prairie State assessment exam, and it was more of a concern that we got every student a little bit of each tested content area. High school doesn't have any Earth and Space science at all\ldots\ And the eighth-grade teacher was mostly focusing on biology. There's kind of a mishmash of all that. 

So in my physical science class, at the end, I might drop in a unit. Well, one was an hour unit on Earth science mostly\ldots When I first got here, it was like, I definitely don't teach astronomy because it seemed like the middle school teacher wanted to do so much of that\ldots I'm not saying that that was good or bad, because I don't know for sure what other parts of the curriculum he was not teaching as much\ldots [Discussion of multiple changes in middle school science teachers.] And so if one of them, I think sixth grade focuses more on Earth and Space, and then the seventh grade and the eighth grade teacher did not cover it after a while, just because of a change of those teachers. And so it's like you can't always adapt to what the students did or didn't know as much.''
\end{quote}

Our findings suggest that even when accounting for the various places astronomy curricula can appear across a science course sequence, a majority of rural high schools provide limited astronomy content exposure for students. 

\subsubsection{Select Cases of Considerable Astronomy}

At the other end of the spectrum, we observed cases of teachers going above and beyond to offer expansive astronomy content to their students. One teacher, with nearly 15 years of teaching experience and a background in biology, served as the sole science instructor at her school and described her ongoing efforts to restructure the freshman-level Earth and Space Science course into two separate offerings: an introductory geology/physical science course and an upper-level elective in astronomy. She attributed the split to a recent statewide mandate to include more climate change content in introductory physical science courses and, rather than sacrificing astronomy---her personal favorite---from the school curriculum, she began building a brand-new course.

\begin{quote}
\textbf{Teacher:} ``Well, I think it's going to be fairly standard for an astronomy course just at a high school level. We start with solar system formation, then we go into the planets, then we go to star formation. That's usually about all that I can cover in a semester. So I'm not really sure what the second semester is going to look like until I do it. I'll definitely try to go through more like galaxies and, since it will be an upper-level elective, I'm going to try to include more of the actual physics in it. But just a little bit---not enough to scare them off---but, you know, like the gravity equation and talking about the speed of light and all that stuff. Possibly talking about life on other planets.''
\end{quote}

At the time of the interview, astronomy was a substantial component of her physical science course, with weekly astronomy touchpoints framed through required course readings.

\begin{quote}
\textbf{Teacher:} ``One of the things I do---and this is actually the reason why I was like, sure, I'll do this, because I think this is kind of a brilliant idea in my own opinion---is that we actually read \textit{Project Hail Mary} as a class.''
\end{quote}

Where reading science journal articles or watching space-themed movies were relatively common, this was the only instance of a teacher using a popular science novel to structure substantial portions of a course to teach astronomy. Students framed weekly check-ins around the novel and used it to anchor broader discussions in physics and biology.

Additionally, one of our earliest interviews featured a teacher who had created a full-semester astronomy course from scratch, despite having no formal college coursework in astronomy. The course featured four major projects integrating NGSS-aligned concepts with popular astronomy films, with the second half of the semester dedicated to discussions of Drake's Equation and astrobiology, culminating in student essays.

This teacher described the course as a structural response to scheduling pressures. It served students who did not wish to enroll in the only other course offered during that period (Spanish I) and who were not interested in his physics or chemistry courses.

\begin{quote}
\textbf{Teacher:} ``So this is where they came---the students' and administrators' solution was they take my astronomy---and so I really learned to teach classes of kids who may not have been super motivated. With the kids who are in Astronomy, I specifically found a textbook with no math\ldots They're the ones that don't want to be in the more challenging classes.''
\end{quote}

 Finally, our sample included one dual-credit astronomy course, offered in two separate sections during a single semester and enrolling approximately 22\% of the school’s total student body. This course served as the upper limit of our rubric, representing the most robust and extensive astronomy content exposure OTL observed in the study, with multiple trips and projects as well as a complete suite of rigorous astronomy coursework. The instructor also had a notably atypical background for our sample, as the only participant to hold a master’s degree in astronomy.

\subsubsection{2024 Eclipse impact on Extent Assessment}

These interviews took place in the months surrounding a surge in public interest generated by the April 8, 2024 solar eclipse, which passed over southern and central Illinois. Nine teachers specifically cited the event as sparking the creation of new or improved astronomy units for their courses, similar to the cases presented below. As such, this timing may represent a local maximum in the amount of astronomy content being covered in Illinois science classrooms. This shift can be seen in the three cases below: \newline

\textbf{Case 1:}
\begin{quote}
\textbf{Interviewer:} Do your students ever show enthusiasm toward using telescopes or talking about space in your classes?

\textbf{Teacher:} Not really. No, but I don't know if that is because we don't have any availability for that kind of class content or what.

\textbf{Interviewer:} Do you think that if there were external, less frequent sources of astronomy content---like the solar eclipse or the recent \textit{aurora borealis}---you would want to incorporate that into your class or your curriculum?

\textbf{Teacher:} Well, we do with the eclipse---the last few eclipses---I have incorporated that during that time period, but it's not on a regular basis.
\end{quote}

\textbf{Case 2:}
\begin{quote}
\textbf{Teacher:} So I would say that with the eclipses we've had over the last year---we've had two of them now, and one seven years ago for this area---that's been a good outlet for covering more of that and dropping in a unit into other classes or tying them into other topics we did throughout the year.
\end{quote}

\textbf{Case 3:}
\begin{quote}
\textbf{Teacher:} We did do the solar eclipse this year. We went down to Newton, Illinois, and I got that all arranged, but other than that there isn't really much we do. We just don't have the resources, and since I don't offer a science course at the moment...
\end{quote}

As seen in each of these schools' cases, astronomy was otherwise weakly present in the curriculum. Nonetheless, teachers capitalized on the exposure opportunity presented by the eclipse. An eclipse-viewing trip alone did not increase a school’s content exposure OTL score; however, astronomy materials that teachers incorporated specifically because of the eclipse were included in the scoring. 

\subsection{RQ2a. Standards Alignment}

By further comparing the observed topic codes from RQ2 with the Illinois Next Generation Science Standards for Earth and Space Science, we can map out these topics as an indirect probe of the prevalence and status of these standards in science classrooms (see Table~\ref{tab:ngss_alignment_full} in the Appendix for list of most relevant NGSS).

While our project focuses solely on astronomy taught at the high school level (9th grade and above), space-related astronomy standards begin much earlier in the school sequence and can ``blend'' into high school classrooms without substantial development beyond their original target audiences. We observe this phenomenon most clearly in the dominance of planetary system properties (solar system objects, planetary sequence, and ``trivia''-like facts about planetary conditions), which do not have a corresponding high school NGSS standard but do appear in a middle school Earth and Space Science learning goal: \textit{MS-ESS1-1: The solar system consists of the Sun and a collection of objects, including planets, their moons, and asteroids, that are held in orbit around the Sun.}

We also note a redundancy in how stellar fusion and chemical element production are treated in state standards. These ideas are distributed across HS-ESS1-1 (which addresses the life cycle of stars and the production of elements through nuclear fusion), HS-PS1-8 (which focuses on nuclear processes, including fission, fusion, and radioactive decay), and HS-ESS3-1 (which connects the availability of natural resources to the processes that formed Earth materials).

\subsection{RQ2b. Curricular Placement}

Interview results revealed that astronomy is more often used as an instructional context (see Table~\ref{tab:skills} for various contexts observed in our interviews) rather than as a separate discipline within science classrooms or course sequences. We observed at least one example of each topic in our data corpus.

\begin{table}[!htbp]
\caption{Examples of core scientific skills teachers reported teaching through astronomy topics.}
\label{tab:skills}
\centering
\scriptsize
\renewcommand{\arraystretch}{1.8}

\begin{tabular}{p{0.30\linewidth} p{0.65\linewidth}}
\toprule
\textbf{Core Skill} & \textbf{Topics Covered} \\
\midrule

Physics &
Red- and blue-shifting galaxies to introduce Doppler shift.\newline
Using the scale of space to emphasize the finite speed of light.\newline
Newtonian gravity and orbital motion through interactions between stars and planets (Kepler's laws). \\

Chemistry &
Nuclear fusion as the source of stellar energy and heavy-element production in stellar deaths. \\

Biology &
Exoplanet conditions and habitable zones to highlight the uniqueness of life on Earth. \\

Math &
Constructing sky-projection boxes to visualize three-dimensional plotting.\newline
Astronomical scale (sizes and distances) to teach ratios, fractions, and scientific notation. \\

Communication \newline and Research &
Using astronomy news articles for reading and writing prompts. \\

Astronomy is \newline Not Present &
11 schools reported no astronomy curriculum. \\

\bottomrule
\end{tabular}
\end{table}

Our data show that for 8\% ($N = 5$) of the sampled high schools, astronomy is placed within a stand-alone, semester-long course. A similar number of schools offer an Earth and Space Science course. And, regardless of the course title, the content varies widely. For example, one teacher reported removing all space-related units from his Earth and Space Science course and replacing them with units focused on climate change.

\subsection{RQ3. Curricular Resources \& Sourcing Methods}

We found that most rural teachers discretionally assemble astronomy classroom materials from multiple sources rather than relying on externally-compiled curricula and its prescribed sequencing. Teachers characterized this approach as a ``flexibility” in selecting instructional materials. In several cases, teachers reported having no formal astronomy curriculum at all. Instead, astronomy content was assembled from a variety of external sources, including NASA educational materials and, more recently, AI-generated lesson plans. This sourcing method also reflects students’ ``spontaneous” space-related conversations in these classrooms, with teachers sometimes allowing students to help determine which \mbox{astronomy} topics are discussed.\\
\vspace{1pt}\\
\textbf{Case 1:}
 \begin{quote}
 \textbf{Teacher:} ``...that [the textbook], or the curriculum we purchased through TPT [Teacher Pay Teachers]. And honestly, I mean, one of the biggest things they always taught us when I was in school was beg, borrow and steal anything. Anything you see. I've had kids bring stuff to me they saw on TikTok, and I'll look it up and hey, that's cool and go from there. But, you know, yeah, the internet has become amazing. Just Google if I need a worksheet on this topic or whatever, and you get all kinds of, you know, different things that I can take and either use as is or just modify, you know, take pieces here and there.”
 \end{quote}

\textbf{Case 2:}
 \begin{quote}
 \textbf{Teacher:} ``Astronomy being the unit I kind of just ‘Hey, this is the life cycle of a star. Hey, these are the planets. Do a research thing on them’... but yeah, so I have no astronomy curriculum. I have absolutely none. [The previous biology teacher] bought, like, a curriculum for astronomy on Teacher Pay Teachers... And then when she left, she kind of gifted that curriculum to me to pull from if I wanted to. But it's also quite advanced for some of these kids. I think it would be great as its own individual class, but picking as a unit kind of thing—it’s hard to jump into. So a lot of the resources I just pulled from NASA. And, recently, I've used AI to help me come up with, like, lessons.”
 \end{quote}

\textbf{Case 3:}
 \begin{quote}
 \textbf{Teacher:} ``So I'm inventing the class as we go along because there's no written curriculum because they went so long without a qualified teacher.”
 \end{quote}

In contrast, in the externally-compiled method teachers rely primarily on professionally designed curricula (e.g., Project Lead the Way, Advanced Placement (AP) Physics, AP Chemistry) without substantial augmentation. These cases also include teachers using a single textbook and its accompanying materials (e.g., ``McGraw-Hill's Inspire Science” or ``Accelerated Scopes Learning”) with minimal modification. However, the use of professional curricula in a science classroom does not imply broad astronomy exposure or substantially increase a school’s total astronomy score on its own. In fact, in the case of AP Physics, astronomy-related content was limited to Kepler’s laws and orbital motion, which aligned with one topic category in our extent rubric. AP Chemistry was even more limited for the purposes of this study; although topics such as fusion could potentially arise in chemistry contexts, AP Chemistry was not used to infer astronomy exposure unless the teacher explicitly framed that content in an astronomical lens. In other words, students with science courses tied closely to non-augmented AP content will have prescribed but limited astronomy opportunity. For AP Physics, this structured ``wrapper” of astronomy regarding gravitation and circular motion sets a baseline that does not necessarily always exist in standard physics conversations on the subject, despite the easy assumption that planetary orbits, and curricular motion and gravity go hand-in-hand.\\
\indent Of the 41 interviews in which curriculum resources were specified, five teachers reported relying on a largely non-augmented professional source for astronomy content. However, in three of the five cases, teachers clarified that they still retained curricular flexibility in deciding which provided materials to use. An additional four teachers described augmenting professionally compiled curricula sequences with externally sourced videos or news stories (e.g., YouTube channels such as Crash Course Astronomy, PBS, or NASA resources), though not to the same degree as the completely self-guided instructors.

 \textbf{Case 1:}
 \begin{quote}
 \textbf{Teacher:} ``Yeah, well, I use a KC12 book, an online textbook, and I just use what they have in there, came up with some stuff from there...”
 \end{quote}
 
 \textbf{Case 2:}
 \begin{quote}
 \textbf{Teacher:} ``So the textbook that I remember actually has a lot of that stuff laid out very well. I haven't had to really supplement all that much...”
 \end{quote}
 
 \textbf{Case 3:}
 \begin{quote}
 \textbf{Teacher:} ``The curriculum comes from the McGraw-Hill Inspire Science texts. I pretty heavily rely on that curriculum. I don't have a whole lot of extra things that I put into it besides what the textbook says to do and the activities that are included within that curriculum.”
 \end{quote} 

Despite potentially higher-than-average workloads, the 17 solitary science teachers in our sample did not show a preference for pre-made curriculum over self-created materials.

\textbf{Special Case – Textbooks:} Standard textbooks, cited in 20 of the interviews, can take on a range of purposes for creating curriculum. In some cases, they were used to support the teacher’s own content knowledge; in others, they provided a structural outline or topic guide to inform the use of other resources. In fewer cases still, textbooks were assigned directly to students as a primary means of delivering astronomy content (one teacher noted that this use-case risks “classroom mutiny”, but they elected to do it anyway.) Some teachers treat textbooks as a “curated curriculum”, whereas others do not.

If a teacher specified that a single textbook informed all of their curriculum decisions, they were classified under “Provided/Externally Compiled” source. As this was rarely the case, we found it more intuitive to treat textbooks as one of many resources a teacher could elect to use. Our interview did not collect specific text names, but those that were specified were all lower-level Earth and Space science texts or generalized physical science texts.

Of all the resources mentioned, physical (or online PDF) textbooks seem to have the greatest divide in teachers' perception of usefulness and are frequently (N $\approx$ 4) referred to as “outdated” (e.g. published Pre-Pluto-Planetary Demotion circa 2006.) We present the full list of resources, their frequencies, and notes on adaptations to class in Table \ref{tab:sourcing}.

\begin{table}[!htbp]
\caption{Resources teachers reported using when constructing astronomy instruction.}
\label{tab:sourcing}
\centering
\scriptsize
\renewcommand{\arraystretch}{1.2}
\setlength{\tabcolsep}{3pt}

\begin{tabular}{p{0.70\linewidth} c}
\toprule
\textbf{Resource Type} & \textbf{Count} \\
\midrule

Textbooks / chapters / online textbook sections & 20 \\
Web sources (PhET, NASA, etc.) & 16 \\
YouTube & 15 \\
Teachers Pay Teachers / other teachers' slides & 12 \\
Other & 8 \\
Technology (telescopes) & 7 \\
Movies & 6 \\
Planetarium (mobile or fixed) & 6 \\
Outdoor observing (night sky) & 4 \\
Technology (VR) & 2 \\
Phone apps & 2 \\
News articles & 2 \\
Novels & 1 \\

\midrule
\multicolumn{2}{l}{\textbf{Professional Organization Curricula (e.g., PLTW, AP)}}\\
Little to no adaptation (used as provided) & 5 \\
Adapted or augmented with self-sourced materials & 4 \\

\bottomrule
\end{tabular}
\end{table}

\subsubsection{Planetariums as a Resource}

Planetariums, the arguable face of public astronomy education, were mentioned by six sampled teachers. Three had incorporated mobile, inflatable planetariums, typically borrowed from their Regional Office of Education. The other three described field trips to permanent planetarium facilities as part of their science instruction within the 8 years prior to our interview. However, of these 6 instances of planetarium use, 5 were targeted towards middle school classes also covered by the high school teacher but could sometimes include high school science students. This level of use contrasts earlier findings by \citep{Plummer2010}, who reported that 50\% of responding Philadelphia-area teachers indicated planetariums as a resource for their astronomy curriculum. 

\subsubsection{Night Observing as a Resource}

Despite an intuitive relationship between rural communities and dark sky availability, night observing sessions are rare in rural schools. Both solar and night observing --- whether past, infrequent, incidental, community-driven, or even considered for the future --- were mentioned by 12 teachers. In three of these 12 schools, or just 5\% of the total sample, outdoor observing was a semi-structured, science-course component.

In four schools, observing nights had occurred as one-off, optional instructional opportunities for students and were not structured as part of any science course. Notably, two of those four one-off events were organized by enthusiastic student alumni in collaboration with community astronomy club resources (rather than direct school resources).

An additional two schools had offered night-sky observing programs but had discontinued them more than seven years prior to the interview, with no plans to reinstate them. In the final case, the teacher noted that the student-run science club had discussed organizing a night-sky observing event as part of the school’s broader community science outreach effort, though such a program had not yet been implemented. In these cases, teachers cite challenges with scheduling required for nighttime events and weather, rather than issues with telescope access. 

\subsubsection{AI-based Curriculum Resources}

Two teachers described incorporating AI into astronomy discussions in their classrooms, though they did so under markedly different circumstances. One teacher discussed the use of AI to solve rudimentary astronomy equation-based problems and prompted his students find errors in its work. The other discussed the use of AI to create classroom projects, and did not address the errors. One such error included presenting ``blue dwarf stars” as real, main sequence stars. We believe this error resulted from the teacher’s prompt requesting a specific number of groups to be created which exceeded the number of star types. These interviews were conducted in the Spring and Fall of 2023, and AI has since undergone major improvements (making both scenarios less likely to occur in future classrooms.)

\subsubsection{Computational Astronomy Skills: An Emerging Trend}

Virtual reality (VR) tools were mentioned infrequently, but are both being used or being actively sought out by teachers. In these few cases --- noticeably where smaller class sizes allowed for more spending per student on headsets --- teachers used VR to allow students to explore planetary surfaces (e.g. Mars, Venus) or generally fly through the solar system for scale conversations. VR served primarily as “just-for-fun” aspects of general science courses and did not have a considerable amount of paired curriculum. On the other hand, computational astronomy opportunities, such as Python notebooks or astronomy data labs, were not widely pursued. One teacher described intentionally developing Python skills labs with her 5th grade students, and expressed her intent to eventually create a similar notebook-based lab for her high schoolers (but not necessarily astronomy-based). Another teacher, with 20+ years teaching experience and one of the 5 eponymous astronomy courses in our sample, referenced hands-off, student-led independent projects that could involve exoplanet databases, although the extent of coding integration was unclear, and ultimately, student-determined. Overall, while both of these resources were equally rare in our sample, they certainly exhibited comparatively different trajectories.

\section{Discussion}

Our study examines the extent of opportunities to learn astronomy in rural Illinois high schools. After establishing the representativeness of our sample, we evaluated how closely the astronomy instruction described by teachers aligned with state standards, where that instruction appeared within the broader science curriculum (if at all), and how teachers sourced their course materials. Because astronomy rarely exists as a standalone subject, understanding its presence required looking beyond course titles and into the individual units, activities, and topics embedded across the other core science disciplines. We do not argue this fragmentation is a unique phenomenon to rural populations, but acknowledge it is potentially more severe given the plethora of environmental circumstances which prevent sustained and in-depth astronomy coursework. Below, we discuss these key findings in relation to prior literature and provide recommendations for future research and practice. 

\subsection{Fragmented Status of Astronomy Instruction in Illinois’ Rural High Schools}
 
Our findings reinforce previous descriptions of astronomy as a fragmented subject distributed across multiple science domains \cite{Plummer2010,vieyra2020integration,Crull1949}. Rather than appearing as a standalone elective, astronomy was more frequently incorporated into physical science, Earth science, physics, or chemistry courses (RQ2b). Even after accounting for these varied places in which astronomy can appear, however, we observed that many students still had limited opportunity to learn astronomy in their schools: 17\% of sampled schools reported no astronomy content after the eighth grade, while an additional 29\% fell well short of expected astronomy standards (RQ2a). 

When astronomy \textit{was} present, it presented as an engaging context through which students could practice skills such as interpreting graphs, developing a sense of scale, and applying broader forms of scientific reasoning. These limited learning experiences can still be valuable without resembling an astronomer’s ideal of either a fully fledged astronomy laboratory course or a low-mathematics introductory elective. Indeed, the significant effort teachers expended to integrate astronomy ``wrappers" into their instruction points to the value they perceived these experiences to hold for students.

Improving opportunities to learn astronomy in rural schools will therefore require support that reflects this fragmented reality. Rather than presuming that schools can adopt complete astronomy courses, curricular support should account for the existing courses, schedules, and student populations into which astronomy must fit.

\subsection{Teacher-Assembled Curricula and Its Constraints on Opportunities to Learn}

Our findings reveal a largely decentralized approach to sourcing astronomy curricula. Teachers described drawing materials from a wide range of sources, including outdated textbooks, online videos, popular films, materials shared by other teachers, and, rarely, professionally developed curricula (RQ3). Even when using these professional sources, teachers often selected from or supplemented the available materials according to their classroom needs. There were no cases in our sample of teachers offering a full-semester astronomy course from a pre-made textbook or professionally compiled resource, as teachers described doing for other science courses. 

On one hand, sourcing flexibility allowed teachers to introduce astronomy in ways that fit their courses, students, and local circumstances. On the other hand, it placed responsibility for assembling suitable materials squarely on the teachers themselves. Even limited astronomy instruction can be a time-intensive undertaking within systems that neither directly reward that work through state testing\footnote{Changes in Illinois science testing may have weakened the explicit assessment incentive for covering astronomy [55].} nor systematically support it. 

These results do not establish that teacher-assembled materials are necessarily less effective than professionally compiled curricula. In fact, several teachers used them to construct substantial and engaging astronomy experiences. We do, however, show that this approach does not produce a consistent baseline for what astronomy topics students are exposed to. The larger questions of what students gain from these varied collections of materials, and whether they achieve the broader outcomes astronomy might support as a potential gateway science, remain unanswered.

\subsection{Astrobiology as a Gateway for Rural Science Engagement}

When we combine the observed trends from our sample, the astronomy subfield of astrobiology positions itself as a particularly promising pathway for expanding astronomy OTL in rural schools. This potential directly follows from its alignment with teachers’ existing backgrounds in the life and chemical sciences, its connections to popular media, answers towards the origin of life, student interests, and its ability to bridge subjects already robustly present in rural science curricula. Planetary habitability and the search for extraterrestrial life provide a natural bridge among biology, chemistry, and Earth science that can be satisfyingly presented without the barrier of advanced mathematics. Moreover, an astrobiology unit could address NGS standards by asking students to use evidence from meteorites, lithospheric strata, and other planetary surfaces to reconstruct Earth’s early history and to argue from evidence how life and Earth’s systems shaped one another. Kepler’s laws make a return here, too, with the same orbital algebra as before showing up once again as students consider what a planet’s orbit might tell them about energy received from its host star. In this regard, there already exists a full-year high school curriculum, \textit{Astrobiology: An Integrated Science Approach}, where the authors take all of the previously-acknowledged science disciplines and further drive the science connection to sociology, ethics, and psychology \cite{tercAstrobiologyCurriculum}.

This interdisciplinary understanding of astrobiology has strong precedent in education modernization efforts \cite{staley2003astrobiology, arino2012astrobiology, barge2013travelingAstrobiology}. For example, the Minority Institution Astrobiology Collaborative (MIAC) field-tested \textit{Astrobiology in Secondary Classrooms} course modules designed for chemistry and Earth science courses at eight U.S. sites serving students from groups underrepresented in STEM with significant success \cite{arino2012astrobiology}. It is in this collective spirit we argue that, particularly in rural schools, using astrobiology as a thematic ``wrapper'' for introductory science courses or as a standalone course could make astronomy content easier for teachers to incorporate and for students to engage with.

\subsection{Implications for Future Research and Curricular Support}

Sustained improvement in rural astronomy education requires a multi-pronged strategy addressing curriculum design and access, teacher support, and further research. First, curriculum developers could partner with rural educators to co-design modular, NGSS-aligned astronomy units that fit into existing physical and life science courses. Alongside these resource improvements, professional development initiatives might focus on training rural teachers to source and implement high-quality science materials. University partnerships have been specifically encouraged as a means of increasing OTL in rural schools \cite{miley2019opportunity}.

Our observed need for greater institutional support is not new. Rather, this call-to-action is almost as longstanding as modern astronomy courses are themselves. In 1977, Jeanne E. Bishop argued that experienced astronomy teachers and astronomers should develop curricular materials together ``with equal responsibility,'' concluding that neither group could develop effective programs alone \cite{Bishop1977}. She further recommended expanding college-based workshops and in-service courses that address both astronomy content and the effective use of available teaching resources. Partnerships between rural teachers and university astronomers could distribute the work of locating and evaluating materials while ensuring that resulting resources remain accurate, current, and practical for the classrooms in which they will be used. 

Finally, future research can further examine the underlying pedagogical motivations that lead teachers to prioritize or omit astronomy topics, as well as how teacher-assembled curricula affect students’ long-term conceptual understanding.

\section{Conclusions \& Limitations}

If astronomy curriculum creators and outreach coordinators want to successfully partner with rural science teachers, it is critical that we understand the specific systems shaping astronomy instruction in rural science classrooms. This relationship building begins with recognizing how much astronomy is already present in rural classrooms, as well as the extreme variability in how and where it appears across schools. Knowing these things allows for astronomers to design resources that integrate naturally into existing courses, and, in turn, support sustainable and intentional growth.

While we made deliberate efforts to distinguish between past and current instructional contexts during analysis, some overlap may remain. We also took steps to reduce self-selection bias by using multiple recruitment and interview modalities and allowing teachers to select their preferred communication method. However, as participation was completely voluntary, it is possible that teachers with stronger opinions about astronomy instruction or greater interest in the subject were more likely to participate.

This study is limited to rural schools in Illinois. Rural ``extrema'' vary significantly across the United States, so findings should be interpreted within the specific structural and policy context of rural Illinois or similar Midwestern states.

Ultimately, this paper presents an incomplete portion of the broader rural science system. Two additional critical components---teacher motivations and actual student experiences---will be necessary to fully understand how astronomy education functions in rural high school contexts. Together, these perspectives are essential for ensuring that astronomy education efforts in rural communities are not only expanded, but are also locally meaningful and equitable in their reach. 

\begin{acknowledgments}
We would like to acknowledge the many Illinois high school science teachers who contributed their stories, curricula, time, and perspectives to make this research possible, and the University of Illinois Physics Education Research Team: Sam Engblom, Katie Gifford, Ellen Ouellette and Tim Stelzer, for their mentorship and feedback.

This research was conducted under Institutional Review Board Project IRB24-0256. 
\end{acknowledgments}

\appendix

\newpage
\section{Appendixes}

\begin{table}[!htbp]
 \caption{13 Astronomy Content Categories and Descriptions}
 \label{tab:Topics_defined}
 \centering
 \small
 \renewcommand{\arraystretch}{1.4}
\begin{tabular}{@{}p{0.30\linewidth} p{0.65\linewidth}@{}}
 \toprule
 \multicolumn{1}{c}{\textbf{ Categories }} & 
 \multicolumn{1}{c}{\textbf{Description}} \\
 \addlinespace[0.3em]
 \midrule
 \addlinespace[0.6em]
 \multicolumn{2}{@{}l@{}}{\textbf{\textit{NGSS/Basic\textsuperscript{a} Topics}}} \\
 \addlinespace[0.2em]
 Big Picture Astronomy & Surveys and modern tech, the nature of astronomy science, Big Bang, scale of the Universe, ``generally looking outward" \\
 Earth-based Astronomy Systems & Astronomy as observed from Earth: atmosphere, latitude \& longitude, constellations, tides, meteorite collisions, lunar phases, night sky observations, northern lights \\
 Phenomenon \& Events & Limited observable events, such as solar/lunar eclipses, sun spots and meteor showers \\
 Space Science History & History of the development of astronomy, space missions such as the Apollo program, history of telescopes, human aspects \\
 Kepler's Laws \& Newtonian Gravity & Using Kepler's laws or Newtonian gravity to describe planetary motion; includes rocketry-specific projectile motion \\
 Light & Red-shifting \& Blue-shifting; photons \\
 Non-specific Applied Astronomy & Astronomy in physics and math contexts, but otherwise unspecified \\
 Planetary System Properties & Solar system layout, moon, planetary (non-Earth) and exo-planetary properties, ``moon, Sun, Earth system" \\
 Stellar Physics & Fusion, element production, stellar activities and properties, HR Diagrams \\
 \addlinespace[0.6em]
 \multicolumn{2}{@{}l@{}}{\textbf{\textit{Advanced / Extension Topics}}} \\
 \addlinespace[0.2em]
 Black Holes & Black holes and their properties \\
 Galaxies \& Cosmology & Galaxy properties, formation and dynamics \\
 Advanced Astronomy Subjects & Beyond what is expected at the high school level: GR, Quasars, inflation, dark matter \& dark energy \\
 Life \& Habitability & Life on other planets, astronomical contexts of Earth's life, habitable zones, alien life science \\
 \bottomrule
 \end{tabular}
 \vspace{2pt}
 \begin{minipage}{\columnwidth}
 \scriptsize
 \raggedright
 \textsuperscript{a} When coders determined that a teacher addressed a basic topic at a depth exceeding the standards, the topic could instead be classified as advanced.
 \end{minipage}
\end{table}

\begin{table*}[!htbp]
\caption{The Alignment of Prevalent Astronomy Topics with Illinois NGSS for Earth and Space Sciences}
\label{tab:ngss_alignment_full}
\centering
\small
\renewcommand{\arraystretch}{1.3}

\begin{tabular}{@{}p{0.13\textwidth} p{0.30\textwidth} p{0.23\textwidth} p{0.28\textwidth}@{}}
\hline
\textbf{Standard} & \textbf{Shortened Description} & \textbf{Our Category(s)} & \textbf{Alignment Level Between our Category and NGSS} \\
\hline

HS-ESS1-1 \newline \textit{(similar to HS-PS1-8: fusion)} 
& Develop evidence-based models for stellar lifespans, nuclear fusion, and energy transfer from the Sun to Earth 
& Stellar Physics; \newline Phenomena \& Events 
& Complete match \newline Just sunspots (limited event) \\
\addlinespace
HS-ESS1-2 
& Explain Big Bang Theory using spectra, CMB, galaxy redshifts, and matter composition via stellar and ISM analysis 
& Light; \newline Big Picture Astronomy 
& Redshifting (Doppler) \newline Just Big Bang/CMB (uncommon) \\
\addlinespace
HS-ESS1-3 
& Stellar chemical production over stellar lifecycles 
& Stellar Physics 
& Complete match \\
\addlinespace
HS-ESS1-4 
& Use equations to predict orbital motion of solar system objects 
& Kepler’s Laws \& Newtonian Gravity 
& Complete match \\
\addlinespace
HS-ESS1-6 
& Use evidence from Earth materials, meteorites, and planetary surfaces to explain early Earth formation 
& Earth-Based Astronomy Systems \newline Planetary System Properties 
& Earth-specific surfaces only \newline Non-Earth surfaces (uncommon) \\

\hline
\end{tabular}
\end{table*}

\newpage
\nocite{Greenough2015,WilkenInPrep}
\bibliography{bib}

@ARTICLE{Bergstrom2016,
       author = {{Bergstrom}, Zoey and {Sadler}, Philip and {Sonnert}, Gerhard},
        title = "{Evolution And Persistence Of Students' Astronomy Career Interests: A Gender Study}",
      journal = {Journal of Astronomy \& Earth Sciences Education},
         year = 2016,
        month = may,
       volume = {3},
       number = {1},
        pages = {77},
          doi = {10.19030/jaese.v3i1.9690},
       adsurl = {https://ui.adsabs.harvard.edu/abs/2016JAESE...3...77B}
}

@article{Talafian2025,
  author  = {Talafian, Hamideh and Lundsgaard, Mads and Mahmood, M. and Shafer, D. and Stelzer, Timothy and Kuo, Eric},
  title   = {Responsive professional development: A facilitation approach for teachers' development in a physics teaching community of practice},
  journal = {Teaching and Teacher Education},
  year    = {2025},
  volume  = {153},
  pages   = {104812},
  doi     = {10.1016/j.tate.2024.104812}
}

@techreport{Desimone2015,
  author      = {Desimone, Laura M. and Garet, Michael S.},
  title       = {Best Practices in Teachers' Professional Development in the United States},
  year        = {2015},
  institution = {U.S. Department of Education}
}

@book{NGSS2013,
  author    = {{NGSS Lead States}},
  title     = {Next Generation Science Standards: For States, by States},
  year      = {2013},
  publisher = {National Academies Press},
  address   = {Washington, DC},
  doi       = {10.17226/18290}
}

@article{Saw2021,
author = {Guan K. Saw and Charlotte A. Agger},
title ={STEM Pathways of Rural and Small-Town Students: Opportunities to Learn, Aspirations, Preparation, and College Enrollment},
journal = {Educational Researcher},
volume = {50},
number = {9},
pages = {595-606},
year = {2021},
doi = {10.3102/0013189X211027528},
URL = {https://doi.org/10.3102/0013189X211027528},
eprint = {https://doi.org/10.3102/0013189X211027528}
}

@article{Fitzgerald2016InquiryAstronomy,
  author    = {Fitzgerald, Michael and McKinnon, David H. and Danaia, Lena and Deehan, James},
  title     = {A Large-Scale Inquiry-Based Astronomy Intervention Project: Impact on Students' Content Knowledge, Performance, and Views of their High School Science Classroom},
  journal   = {Research in Science Education},
  volume    = {46},
  number    = {6},
  pages     = {901--916},
  year      = {2016},
  doi       = {10.1007/s11165-015-9486-6},
  issn      = {1573-1898},
}

@article{Flohic2017Comparing,
  author  = {Flohic, H.},
  title   = {Comparing the Impact of an Astronomy Course and a Science and Society Seminar on Undergraduate Students' Attitudes Toward Science},
  journal = {Journal of Astronomy \& Earth Sciences Education},
  volume  = {4},
  number  = {2},
  year    = {2017},
  url     = {https://journals.modernsciences.org/index.php/JAESE/article/view/74},
}

@article{lyons2014relevant,
  author  = {Lyons, Terry and Quinn, Frances},
  title   = {How Relevant Are Science Curricula for Rural and Remote Students?},
  journal = {Australian and International Journal of Rural Education},
  year    = {2014},
  volume  = {24},
  number  = {2},
  pages   = {37--44},
  publisher = {Society for the Provision of Education in Rural Australia},
  url     = {https://search.informit.org/doi/10.3316/informit.642344234789794}
}

@article{Anderson2011,
author = {Rick Anderson and Beng Chang},
title = {Mathematics Course-Taking in Rural High Schools},
journal = {Journal of Research in Rural Education},
volume = {26},
number = {1},
pages = {1--10},
year = {2011},
}

@article{baird1994comparison,
  title={Comparison of perceptions among rural versus nonrural secondary science teachers: A multistate survey},
  author={Baird, William E. and Prather, J. Preston and Finson, Kevin D. and Oliver, J. Steve},
  journal={Science Education},
  volume={78},
  number={6},
  pages={555--576},
  year={1994},
  doi={10.1002/sce.3730780603}
}

@article{tran2023teacher,
  title={Teacher curriculum competence: How teachers act in curriculum making},
  author={Tran, Dung and O’Connor, Brooke R.},
  journal={Journal of Curriculum Studies},
  volume={56},
  number={1},
  pages={1--16},
  year={2023},
  doi={10.1080/00220272.2023.2271541}
}

@article{Greenough2015,
author = {Richard Greenough and Steven R. Nelson},
title = {Recognizing the Variety of Rural Schools},
journal = {Peabody Journal of Education},
volume = {90},
number = {2},
pages = {322--332},
year = {2015},
publisher = {Routledge},
doi = {10.1080/0161956X.2015.1022393}
}

@article{campbell2013coding,
  title={Coding in-depth semistructured interviews: Problems of unitization and intercoder reliability and agreement},
  author={Campbell, John L. and Quincy, Charles and Osserman, Jordan and Pedersen, Ove K.},
  journal={Sociological Methods \& Research},
  volume={42},
  number={3},
  pages={294--320},
  year={2013},
  doi={10.1177/0049124113500475},
  url={https://doi.org/10.1177/0049124113500475}
}

@article{Sadler1990, title={Science Teaching through its Astronomical Roots}, volume={105}, DOI={10.1017/S0252921100086905}, journal={International Astronomical Union Colloquium}, author={Sadler, Philip and Luzader, William }, year={1990}, pages={257–276}}

@ARTICLE{Plummer2010,
       author = {{Plummer}, Julia and {Zahm}, Valerie},
        title = "{Covering the Standards: Astronomy Teachers' Preparation and Beliefs}",
      journal = {Astronomy Education Review},
         year = 2010,
        month = jan,
       volume = {9},
       number = {1},
        pages = {010110},
          doi = {10.3847/AER2009077},
       adsurl = {https://ui.adsabs.harvard.edu/abs/2010AEdRv...9a0110P}
}

@ARTICLE{Goodpaster2023,
       author = {{Goodpaster}, Kasey, P. S. and {Adedokun}, Omolola A. and {Weaver}, Gabriela C.},
        title = "{Teachers' Perceptions of Rural STEM Teaching: Implications for Rural Teacher Retention}",
      journal = {The Rural Educator},
         year = 2012,
       volume = {33},
       number = {3},
        pages = {9-22},
          doi = {10.35608/ruraled.v33i3.408}
}

@article{Krumenaker2009,
  author       = {Larry Krumenaker},
  title        = {The Modern U.S. High School Astronomy Course, Its Status and Makeup, and the Effects of No Child Left Behind},
  journal      = {Astronomy Education Review},
  volume       = {8},
  number       = {1},
  pages        = {010107--1},
  year         = {2009},
  doi          = {10.3847/AER2009042},
  publisher    = {The American Astronomical Society},
  url          = {https://iopscience.iop.org/article/10.3847/AER2009042}
}

@article{vieyra2020integration,
  title   = {Integration of Earth and Space Science Contexts for Teaching Physics},
  author  = {Vieyra, Rebecca E. and Bailey, James M. and Lopez, Ramon E. and McAuliffe, Colin},
  journal = {Physics Education},
  volume  = {55},
  number  = {5},
  pages   = {055026},
  year    = {2020},
  doi     = {10.1088/1361-6552/ab9f92},
  url     = {https://doi.org/10.1088/1361-6552/ab9f92}
}

@techreport{NCES_Report2014,
  author       = {Kena, Grace and Aud, Susan and Johnson, Frank and Wang, Xiaolei and Zhang, Jijun and Rathbun, Amy and Wilkinson-Flicker, Sidney and Kristapovich, Paul},
  title        = {The Condition of Education 2014},
  institution  = {U.S. Department of Education, National Center for Education Statistics},
  type         = {NCES Report},
  number       = {NCES 2014-083},
  year         = {2014},
  address      = {Washington, DC},
  url          = {https://nces.ed.gov/pubs2014/2014083.pdf}
}

@article{mccracken1991differences,
  author  = {McCracken, J. D. and Barcinas, J. D. T.},
  title   = {Differences between Rural and Urban Schools, Student Characteristics, and Student Aspirations in Ohio},
  journal = {Journal of Research in Rural Education},
  volume  = {7},
  number  = {2},
  pages   = {29--40},
  year    = {1991},
  month   = dec,
  url     = {https://jrre.psu.edu/sites/default/files/2019-08/7-2_3.pdf},
  note    = {Accessed: 2025-09-21}
}

@article{goldhaber2020teacher,
  author  = {Goldhaber, Dan and Strunk, Katharine O. and Brown, Nate and Naito, Natsumi and Wolff, Michael},
  title   = {Teacher Staffing Challenges in California: Examining the Uniqueness of Rural School Districts},
  journal = {AERA Open},
  volume  = {6},
  number  = {3},
  pages   = {1--20},
  year    = {2020},
  doi     = {10.1177/2332858420951833},
  url     = {https://doi.org/10.1177/2332858420951833}
}

@techreport{BrewerStacz1996,
  author      = {Brewer, Dominic J. and Stacz, Catherine},
  title       = {Enhancing Opportunity to Learn Measures in NCES Data},
  year        = {1996},
  institution = {RAND Corporation},
  address     = {Santa Monica, CA}
}

@inproceedings{BursteinWinters1994,
  author    = {Burstein, Leigh and Winters, Lynn},
  title     = {Models for Collecting and Using Data on Opportunity to Learn at the State Level: OTL Options for the CCSSO SCASS Science Assessment},
  booktitle = {Workshop on Models for Collecting and Using Opportunity to Learn at the State Level, CCSSO National Conference on Large Scale Assessment},
  year      = {1994},
  month     = jun,
  address   = {Albuquerque, NM}
}

@book{Marzano2000,
  author    = {Marzano, Robert J. and Gaddy, Barbara B. and Dean, Carolyn},
  title     = {What Works in Classroom Instruction},
  publisher = {Mid-Continent Research for Education and Learning (McREL)},
  year      = {2000},
  address   = {Aurora, CO}
}

@article{McDonnell1995,
  author  = {McDonnell, Lorraine M.},
  title   = {Opportunity to Learn as a Research Concept and a Policy Instrument},
  journal = {Educational Evaluation and Policy Analysis},
  year    = {1995},
  volume  = {17},
  number  = {3},
  pages   = {305--322}
}

@article{Porter1995,
  author  = {Porter, Andrew C.},
  title   = {Research News and Comment: The Uses and Misuses of Opportunity-to-Learn Standards},
  journal = {Educational Researcher},
  year    = {1995},
  volume  = {24},
  number  = {1},
  pages   = {21--27}
}

@techreport{BlankPorterSmithson2001,
  author      = {Blank, Rolf K. and Porter, Andrew and Smithson, John},
  title       = {New Tools for Analyzing Teaching, Curriculum and Standards in Mathematics and Science: Results from the Survey of Enacted Curriculum Project},
  institution = {Council of Chief State School Officers},
  year        = {2001},
  address     = {Washington, DC}
}

@article{Stevens1996,
  author  = {Stevens, Flora I.},
  title   = {The Need to Expand the Opportunity to Learn Conceptual Framework: Should Students, Parents, and School Resources Be Included?},
  journal = {Educational Researcher},
  year    = {1996},
  volume  = {25},
  number  = {4},
  pages   = {20--28}
}

@article{LaCour2017,
  author  = {LaCour, Scott E. and York, Andrew and Welner, Kevin and Valladares, Maria R. and Kelley, Laura M.},
  title   = {Learning from Schools that Close Opportunity Gaps},
  journal = {Phi Delta Kappan},
  year    = {2017},
  volume  = {99},
  number  = {1},
  pages   = {8--14},
  doi     = {10.1177/0031721717734197}
}

@incollection{Gee2008,
  author    = {Gee, James Paul},
  title     = {A Sociocultural Perspective on Opportunity to Learn},
  booktitle = {Assessment, Equity, and Opportunity to Learn},
  editor    = {Moss, Pamela A. and Pullin, Diana C. and Gee, James Paul and Haertel, Edward H. and Young, Lauren J.},
  pages     = {76--108},
  year      = {2008},
  publisher = {Cambridge University Press},
  address   = {New York}
}

@incollection{GreenoGresalfi2008,
  author    = {Greeno, James G. and Gresalfi, Melissa S.},
  title     = {Opportunities to Learn in Practice and Identity},
  booktitle = {Assessment, Equity, and Opportunity to Learn},
  editor    = {Moss, Pamela A. and Pullin, Diana C. and Gee, James Paul and Haertel, Edward H. and Young, Lauren J.},
  pages     = {170--199},
  year      = {2008},
  publisher = {Cambridge University Press},
  address   = {New York}
}

@article{KangTalafianTschida2023,
  author  = {Kang, Hsun and Talafian, Hamideh and Tschida, Peter},
  title   = {Expanding Opportunities to Learn in Secondary Science Classrooms Using Unconventional Forms of Classroom Assessments},
  journal = {Journal of Research in Science Teaching},
  year    = {2023},
  volume  = {60},
  number  = {5},
  pages   = {1053--1091},
  doi     = {10.1002/tea.21827}
}

@article{Perry2024,
  author  = {Perry, Laura B. and Thier, Michael and Beach, Pamela and Anderson, Richard C. and Thoennessen, Nathan M. and Roberts, Peter},
  title   = {Opportunities and Conditions to Learn (OCL): A Conceptual Framework},
  journal = {Prospects},
  year    = {2024},
  volume  = {54},
  number  = {1},
  pages   = {55--72},
  doi     = {10.1007/s11125-023-09645-6}
}

@article{Wang1998,
  author  = {Wang, Jianjun},
  title   = {Opportunity to Learn: The Impacts and Policy Implications},
  journal = {Educational Evaluation and Policy Analysis},
  year    = {1998},
  volume  = {20},
  number  = {3},
  pages   = {137--156}
}

@article{AbediHerman2010,
  author  = {Abedi, Jamal and Herman, Joan},
  title   = {Assessing English Language Learners’ Opportunity to Learn Mathematics: Issues and Limitations},
  journal = {Teachers College Record},
  year    = {2010},
  volume  = {112},
  number  = {3},
  pages   = {723--746}
}

@article{Boscardin2005,
  author  = {Boscardin, Christy K. and Aguirre-Muñoz, Zenaida and Stoker, Ginger and Kim, Jihee and Kim, Mina and Lee, Jaeho},
  title   = {Relationship Between Opportunity to Learn and Student Performance on English and Algebra Assessments},
  journal = {Educational Assessment},
  year    = {2005},
  volume  = {10},
  number  = {4},
  pages   = {307--332}
}

@techreport{McDonnell1990,
  author      = {McDonnell, Lorraine M.},
  title       = {Discovering What Schools Really Teach: Designing Improved Coursework Indicators},
  institution = {RAND Corporation},
  year        = {1990},
  address     = {Santa Monica, CA},
  number      = {JR-02}
}

@article{Winfield1987,
  author  = {Winfield, Linda F.},
  title   = {Teachers' Estimates of Test Content Covered in Class and First-Grade Students' Reading Achievement},
  journal = {The Elementary School Journal},
  year    = {1987},
  volume  = {87},
  number  = {4},
  pages   = {437--454}
}

@book{StevensonStigler1994,
  author    = {Stevenson, Harold W. and Stigler, James W.},
  title     = {The Learning Gap: Why Our Schools Are Failing and What We Can Learn from Japanese and Chinese Education},
  publisher = {Simon and Schuster},
  year      = {1994},
  address   = {New York}
}

@misc{NCESLocale,
  author       = {{National Center for Education Statistics}},
  title        = {NCES Locale Classifications and Criteria},
  year         = {2020},
  howpublished = {\url{https://nces.ed.gov/programs/edge/docs/NCES_Locale_Framework.pdf}},
  note         = {Accessed: 2024-08-09},
}

@techreport{Jacob2024,
  author       = {Jacob, Brian A.},
  title        = {The Lasting Effects of the COVID-19 Pandemic on K-12 Schooling: Evidence from a Nationally Representative Teacher Survey},
  institution  = {Annenberg Institute at Brown University},
  year         = {2024},
  number       = {EdWorkingPaper: 24-1020},
  doi          = {10.26300/6gh3-vz18},
  url          = {https://doi.org/10.26300/6gh3-vz18}
}

@software{verbi2024maxqda,
  author = {{VERBI Software}},
  title = {MAXQDA 2024},
  year = {2024},
  type = {Computer software},
  address = {Berlin, Germany},
  url = {https://www.maxqda.com}
}

@online{IllinoisReportCard,
  author       = {{Illinois State Board of Education}},
  title        = {Illinois Report Card},
  year         = {2026},
  url          = {https://www.illinoisreportcard.com/},
  note         = {Accessed: 2026-07-01}
}

@phdthesis{miley2019opportunity,
  title={The Opportunity to Learn: Overcoming the Challenge in Rural America: A Review of the Literature},
  author={Miley, Cristian},
  year={2019},
  school={San Diego State University}
}

@article{teddlie2011mixed,
  title={Mixed methods research},
  author={Teddlie, Charles and Tashakkori, Abbas},
  journal={The Sage handbook of qualitative research},
  volume={4},
  number={1},
  pages={285--300},
  year={2011},
  publisher={Sage, Thousand Oaks, CA}
}

@article{sandelowski2009quantitizing,
  title={On quantitizing},
  author={Sandelowski, Margarete and Voils, Corrine I and Knafl, George},
  journal={Journal of mixed methods research},
  volume={3},
  number={3},
  pages={208--222},
  year={2009},
  publisher={Sage Publications, Sage CA: Los Angeles, CA}
}

@misc{WilkenInPrep,
  author = {Wilken, Spencer and Looney, Leslie W. and Satish, Varun},
  title  = {Systems Supporting Astronomy's Presence in Rural High Schools},
  note   = {Manuscript in preparation},
  year   = {2027}
}

@article{Bishop1977,
  author  = {Bishop, Jeanne E.},
  title   = {United States Astronomy Education: Past, Present, and Future},
  journal = {Science Education},
  year    = {1977},
  volume  = {61},
  number  = {3},
  pages   = {295--305},
  doi     = {10.1002/sce.3730610305}
}

@article{Crull1949,
  author  = {Crull, Harry E.},
  title   = {Astronomy in the Junior High School Curriculum},
  journal = {School Science and Mathematics},
  year    = {1949},
  volume  = {49},
  number  = {5},
  pages   = {371--373},
  month   = may,
  doi     = {10.1111/j.1949-8594.1449.tb06402.x}
}

@article{staley2003astrobiology,
  author  = {Staley, James T.},
  title   = {Astrobiology, the transcendent science: the promise of astrobiology
             as an integrative approach for science and engineering education
             and research},
  journal = {Current Opinion in Biotechnology},
  year    = {2003},
  volume  = {14},
  number  = {3},
  pages   = {347--354},
  doi     = {10.1016/S0958-1669(03)00073-9}
}

@article{arino2012astrobiology,
  author  = {Arino de la Rubia, Leigh S.},
  title   = {The Astrobiology in Secondary Classrooms ({ASC}) Curriculum:
             Focusing Upon Diverse Students and Teachers},
  journal = {Astrobiology},
  year    = {2012},
  volume  = {12},
  number  = {9},
  pages   = {892--899},
  doi     = {10.1089/ast.2012.0841}
}

@article{barge2013travelingAstrobiology,
  author  = {Barge, L. M. and Pulschen, A. A. and Emygdio, A. P. and
             Congreve, C. and Kishimoto, D. E. and Bendia, A. G. and
             de Morais M Teles, A. and DeMarines, J. and Stoupin, D.},
  title   = {Life, the universe, and everything: An education outreach
             proposal to build a traveling astrobiology exhibit},
  journal = {Astrobiology},
  year    = {2013},
  volume  = {13},
  number  = {3},
  pages   = {303--308},
  doi     = {10.1089/ast.2012.0834}
}

@misc{tercAstrobiologyCurriculum,
  author       = {{TERC}},
  title        = {Astrobiology: An Integrated Science Approach},
  howpublished = {TERC curriculum website},
  url          = {https://www.terc.edu/terc_products/astrobiology-an-integrated-science-approach/},
  note         = {Accessed December 4, 2026}
}

\end{document}